# SN 2026ahvu in NGC 1433:
# A Type Ia supernova, a 50 mm telescope and a disputed distance

Guillermo Abramson
*Centro Atómico Bariloche, CONICET and Instituto Balseiro*
*Av. Bustillo 9500, R8402AGP San Carlos de Bariloche, Argentina*
(Email: guillermo.abramson@ib.edu.ar)

**Abstract**

SN 2026ahvu, discovered on 2026 November 2 in the barred spiral NGC 1433, is one of the nearest Type Ia supernovae of recent years, peaking near magnitude 12. I present five epochs of three-channel photometry obtained with a 50 mm Seestar S50 smart telescope from an urban site, calibrated against APASS comparison stars, and fit them with the SALT3 light-curve model. Despite the modest instrument, the fit recovers the time of B-band maximum to within about six hours of the professional result of Seth et al. (2026) and a nearly identical stretch ($x_1 = 0.19 \pm 0.27$ vs 0.18). The red channel, calibrated in Sloan $r'$, reproduces the professional model to within 0.04 mag. The color, and therefore the distance, is limited by channel calibration: with free color the fit gives $c = +0.18 \pm 0.06$ and $\mu = 30.94 \pm 0.16$ (15.4 Mpc), 0.35 mag (about $2\sigma$) from the professional value, while adopting the professional color yields 18.2 to 19.3 Mpc. The blue channel shows a strong color term (about 0.6 mag per magnitude of B−V) caused by calibrating with comparison stars much redder than the supernova. In all cases the supernova rules out the earlier 9.1 Mpc TRGB distance, consistent with the revised TRGB (14.2 Mpc) and planetary nebula (18.9 Mpc) distances. I also review the evidence on the progenitor: the absence of an early flux excess from ejecta-companion interaction, the lack of pre-explosion supersoft X-rays, and the proximity of young star clusters that suggest a prompt ($<100$ Myr) delay time, and I discuss these in the context of single- and double-degenerate scenarios.

## A supernova in a nearby galaxy

On 2026 November 2 at 04:20 UT, the robotic telescope system ATLAS (Tonry et al. 2018) recorded a new source of magnitude 17.06 in its cyan ($c$) band on the galaxy NGC 1433, a barred spiral with an active nucleus in the constellation Horologium (see Figure 1). The object, designated SN 2026ahvu (ATLAS26ncp; Liu et al. 2026), was classified the next day as a very young Type Ia supernova from a spectrum obtained with the DEIMOS spectrograph on the Keck II telescope (Jacobson-Galán et al. 2026).

Type Ia supernovae are runaway thermonuclear explosions of carbon-oxygen white dwarfs in binary systems. Besides their astrophysical interest, they are particularly useful because their luminosity can be “standardized,” which makes them standard candles for cosmological measurements (Phillips 1993; Tripp 1998). Despite their importance, we still do not know for certain which stellar system produces them (Ruiter and Seitenzahl 2025). The classical model, accepted for decades, is a white dwarf that accretes matter from a normal companion star (the so-called “single-degenerate” scenario). In recent years, however, evidence has grown that an alternative mechanism is not only possible but perhaps dominant: the merger of two white dwarfs, known as the “double-degenerate” scenario.

SN 2026ahvu is one of the nearest Type Ia supernovae of recent years. It reached a peak brightness close to magnitude 12, within reach of modest instruments. In this article I present observations made with a 50 mm aperture smart telescope. Fitting them with a light-curve model used by professional teams compares favorably with the first results published by Seth et al. (2026), who combine the photometry and spectroscopy obtained up to early December. I also discuss two open questions to which this supernova can contribute: the distance to NGC 1433 and the nature of its progenitor.

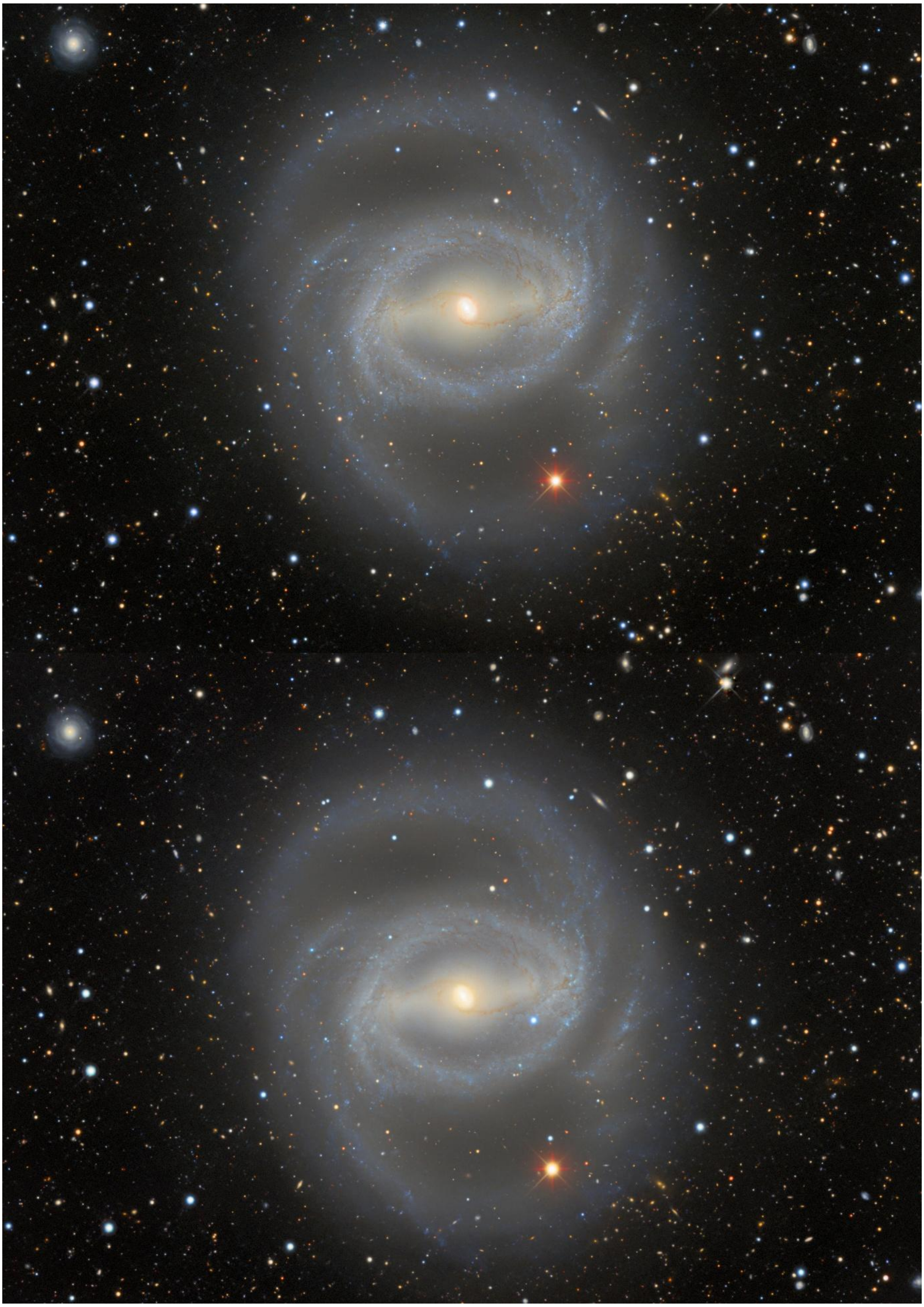

**Figure 1.** NGC 1433 before (18 Nov 2018) and after the supernova SN 2026ahvu (5 Nov 2026), in images from the Víctor Blanco Telescope. Credit: Dark Energy Survey/DOE/FNAL/DECam/CTIO/NOIRLab/NSF/AURA.

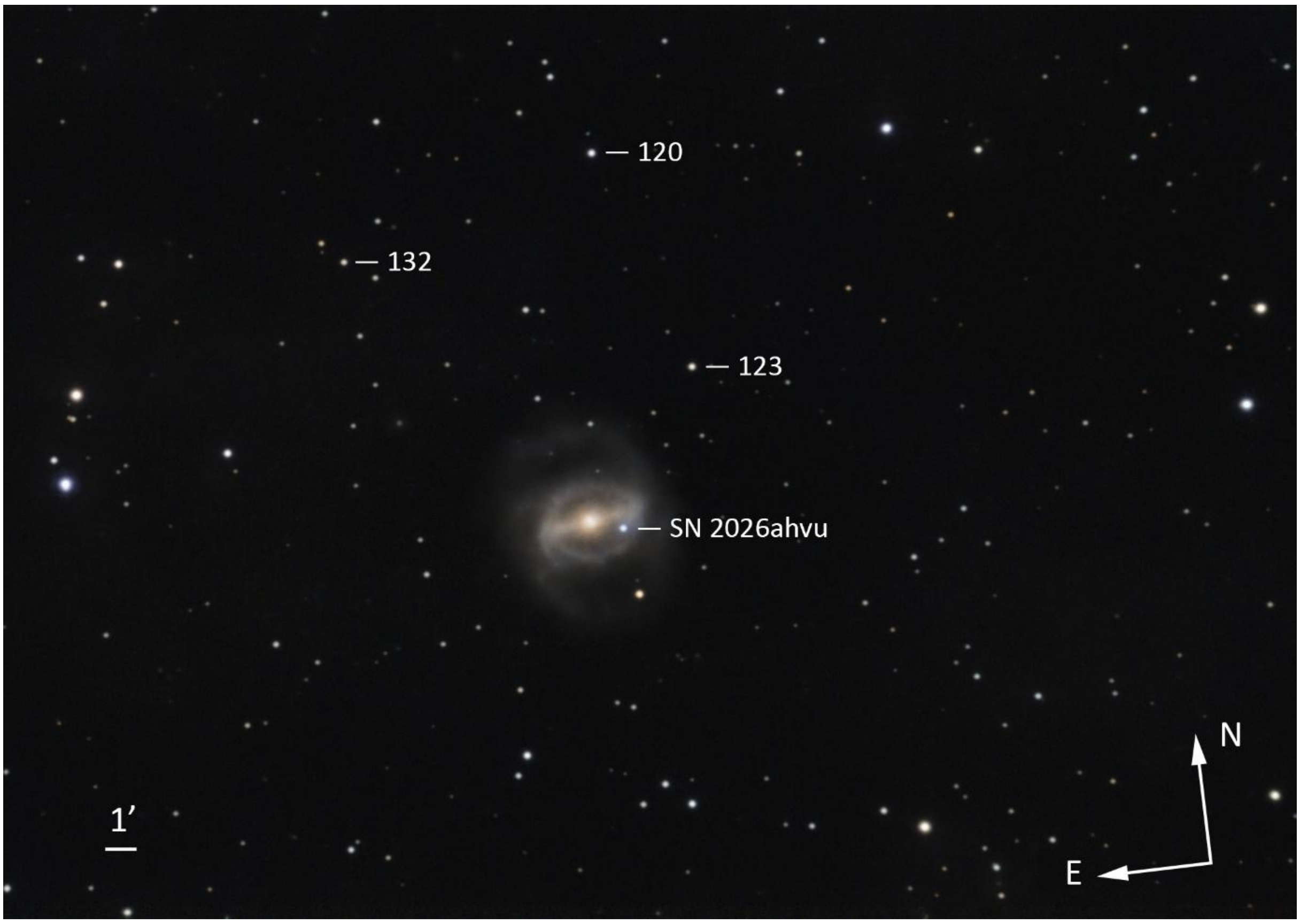

**Figure 2.** NGC 1433 and SN 2026ahvu in a stack of the images taken with the Seestar S50 from Bariloche, Argentina, on the nights of 10, 12, 14 and 26 November, 2026, adding up to 242 minutes. Comparison stars are labeled.

## Observations

The observations were made with a Seestar S50 telescope (a 50 mm f/5 apochromatic refractor with a one-shot color sensor, 2.375 arcsec/px) from the center of the city of San Carlos de Bariloche, Argentina (−41° 08′ 21.6″, −71° 17′ 58.1″; approximately Bortle 6). I obtained five epochs between 2026 November 10 and December 15, the first four with integrations of about one hour each, and the last with just over 7 minutes. Figure 2 shows a stack of the first four set of observations, totaling 242 minutes of exposure. The images of each night were stacked and measured with aperture photometry in Siril (Richard et al. 2024), separately in the three channels of the sensor, which I will call TR, TG and TB (tri-color red, green and blue, following their usual designations).

The calibration used three comparison stars from AAVSO chart X43370AKAA (Table 1). For each epoch I adopt the average of the magnitudes obtained with each star, and the dispersion among them as an estimate of the error (with only three stars, this dispersion should be taken with caution). The results are summarized in Table 2 and were submitted to the AAVSO International Database.

**Table 1.** Comparison stars (AAVSO chart X43370AKAA). Magnitudes are from the AAVSO Photometric All-Sky Survey (APASS) DR10 ($V$ and $B$ are in the Johnson system, while $r'$ is Sloan). The first column is the star's label on the chart.

| Star | AUID | RA, Dec (J2000) | $V$ | $B$ | $r'$ | $B-V$ | Gaia DR3 |
| --- | --- | --- | --- | --- | --- | --- | --- |
| 120 | 000-BQS-021 | 03:41:53.12<br>−47:01:41.6 | 11.981 | 12.587 | 11.886 | 0.606 | 4834203051352943744 |
| 123 | 000-BQS-022 | 03:41:39.19<br>−47:08:48.2 | 12.349 | 13.308 | 12.056 | 0.959 | 4834200783610887680 |

| Star | AUID | RA, Dec (J2000) | $V$ | $B$ | $r'$ | $B-V$ | Gaia DR3 |
|---|---|---|---|---|---|---|---|
| 132 | 000-BQS-024 | 03:42:41.42<br>−47:04:12.4 | 13.181 | 14.08 | 12.94 | 0.899 | 4833451642531262720 |

**Table 2.** Photometry of SN 2026ahvu with the Seestar S50. Times are the mid-points of each series. The phase is counted from the *B*-band maximum of Seth et al. (2026), MJD 61363.45. The dispersion among the three comparison stars is given in parentheses.

| Date (UT) | MJD | Phase (d) | *TR* | *TG* | *TB* | *TB−TG* | Exp. (s) |
|---|---|---|---|---|---|---|---|
| 2026-11-10 02:30 | 61354.104 | −9.35 | 12.72 (0.05) | 12.73 (0.06) | 13.23 (0.09) | 0.50 | 3100 |
| 2026-11-12 02:08 | 61356.089 | −7.36 | 12.42 (0.03) | 12.44 (0.01) | 12.85 (0.12) | 0.41 | 3870 |
| 2026-11-14 02:16 | 61358.095 | −5.36 | 12.18 (0.02) | 12.25 (0.09) | 12.67 (0.11) | 0.42 | 3900 |
| 2026-11-26 00:48 | 61370.033 | +6.58 | 12.13 (0.03) | 12.13 (0.02) | 12.60 (0.07) | 0.47 | 3630 |
| 2026-12-15 02:13 | 61389.092 | +25.64 | 12.89 (0.01) | 13.19 (0.02) | 14.02 (0.13) | 0.83 | 440 |

## The light curve and its fit

The five measured points were fitted with SALT3 (Kenworthy et al. 2021), the spectrophotometric model used to analyze Type Ia supernovae in cosmology, as implemented in the Python package sncosmo (Barbary et al. 2016). SALT3 describes the spectrum of the supernova at each phase as the sum of a mean template and a correction proportional to the stretch parameter, $x_1$, multiplied by a color law of amplitude $c$. The other two free parameters are the time of maximum in the B band, $t_0$, and a normalization equivalent to the apparent magnitude at maximum, $m_{\mathrm{B}}$. The redshift was fixed at $z = 0.003589$, and Galactic extinction, $E(B-V) = 0.0077$ (Schlafly and Finkbeiner 2011), was included with the Fitzpatrick (1999) law.

The *TG* and *TR* magnitudes were fitted as Johnson-Cousins $V$ and $R$ in the Vega system and Sloan $r'$ in the AB system, respectively, following the calibration of the comparison stars, adding in quadrature a minimum error of 0.03 mag to each point. The blue channel was left out of the fit for the reasons explained below. Table 3 compares the result with the SALT3 fit of Seth et al. (2026), which combines photometry from ATLAS, GOTO and the LS4 survey in six bands with dozens of epochs, and Figure 3 shows both curves together with my measurements.

**Table 3.** SALT3 parameters of SN 2026ahvu from the five S50 points and from Seth et al. (2026). The magnitudes at maximum and the decline parameter $\Delta m_{15}(B)$ were computed from each model.

| Parameter | Seestar S50 (*TG + TR*) | Seth et al. (2026) |
|---|---|---|
| $B$ maximum, $t_0$ (MJD) | 61363.19 (Nov 19, 05 UT) | 61363.45 (Nov 19, 11 UT) |
| Stretch $x_1$ | 0.19 ± 0.27 | 0.18 (+0.13/−0.12) |
| Color $c$ | +0.18 ± 0.06 | −0.045 (+0.015/−0.016) |
| $m_{\mathrm{B}}$ (SALT3) | 12.23 ± 0.08 | 11.873 ± 0.019 |
| $B$ and $V$ at maximum (Vega) | 12.23 and 12.01 | 11.88 and 11.89 |
| $\Delta m_{15}(B)$ | 1.03 | 1.05 |
| Distance modulus μ (SH0ES calibration) | 30.94 ± 0.16 | 31.29 ± 0.04 |
| Distance | 15.4 Mpc ± 1.1<br>(50.2 ± 3.6 Mly) | 18.1 Mpc<br>(59.0 Mly) |

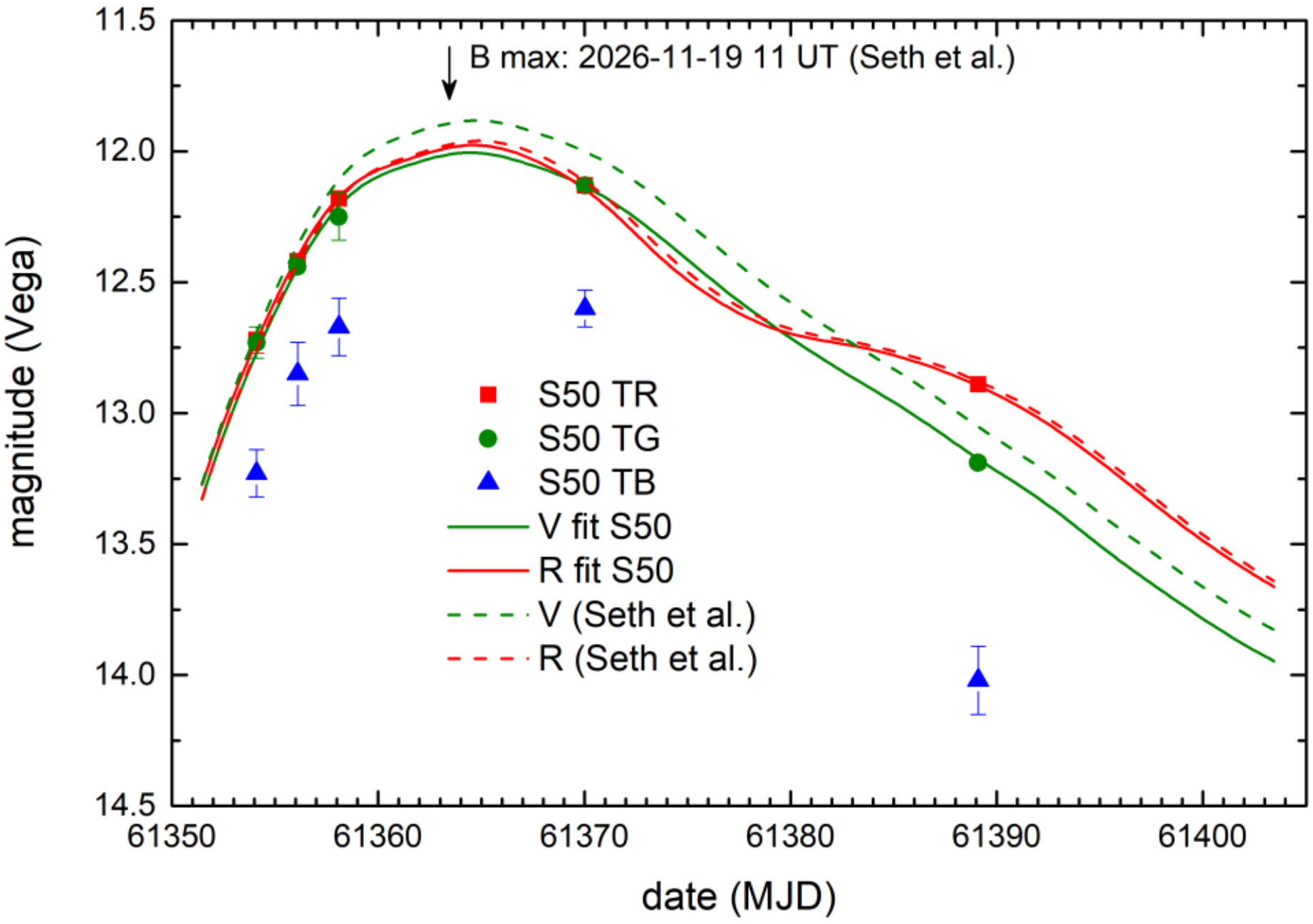

**Figura 3.** Light curve of SN 2026ahvu. Symbols are the Seestar S50 measurements in the *TB*, *TG* and *TR* channels. Solid lines show the SALT3 fit to *TG* and *TR* (as $V$ and $r'$), and dashed lines show the SALT3 model with the parameters of Seth et al. (2026) in $V$ and $R$. The horizontal axis is in modified Julian date (MJD, days since 1858 November 17).

The agreement between the fit to my scarce data, measured with an inexpensive 50 mm telescope from the center of a city, and the ones made with the ATLAS telescopes (1M USD each, according to Tonry, 2018) is remarkable. The time of maximum agrees to within about six hours and the stretch is nearly identical, while the color disagrees, as discussed below. The calibration of the red channel against the $r'$ magnitudes from APASS reproduces the professional model to within 0.04 mag at all epochs. The distance modulus I obtain, $\mu = 30.94 \pm 0.16$, differs by 0.35 mag from that of Seth et al. (2026) with the same calibration, a difference of about $2\sigma$ and of the same order as the 0.27 mag between their own results with two different calibrations. In distance, 15.4 versus 18.1 Mpc, the difference is larger (a factor of 1.17), because the color, and hence the distance, is limited by the calibration of the channels: with a free color, the fit gives $c = +0.18$ and a distance of 15.4 Mpc; adopting the color of Seth et al. (2026) gives between 18.2 and 19.3 Mpc, very close to their value of 18.1 Mpc. The decline rate $\Delta m15(B) \approx 1.03$ mag, typical of a normal Type Ia supernova, comes from the fitted model rather than from a direct measurement, since I have no observations 15 days after maximum.

The origin of the color discrepancy is a systematic offset in the green channel. The *TG* magnitudes are between 0.04 and 0.14 mag fainter than the professional model in $V$, whereas *TR* agrees with the model in $r'$ to within −0.04 and +0.02 mag. With the red channel matching and the green one too faint, the fit interprets the supernova as redder than it is. Differences of this size are expected between different photometric systems. For reference, Seth et al. (2026) find a 0.24 mag difference in $m_B$ between two of their own analyses, depending on the fitting framework and calibration used.

**The blue channel.** The *TB* magnitudes are about 0.55 mag fainter than the model in $B$ before maximum, and the difference decreases as the supernova reddens, vanishing on December 15. A linear fit to this trend gives $TB - B_{\text{mod}} \approx 0.55 - 0.58\ (B-V)_{\text{SN}}$, which vanishes at $B-V \approx 0.94$, precisely the color of the comparison stars (0.61 to 0.96). This is the signature of a color term: the spectral response of the sensor's blue channel differs from the standard $B$ band, and a calibration with stars much redder than the object introduces an error that depends on the object's color. This explains why $TB-TG$ stayed near 0.45 when the supernova actually had $B-V \approx 0$. Including *TB* in the fit produces a spurious color ($c \approx +0.28$) and a poor fit ($\chi^2 = 18.6$). Clearly, with color sensors it is advisable to use comparison stars of a color similar to that of the object, or to determine the color term on a standard field.

## How far away is NGC 1433?

Before the supernova, distance estimates to NGC 1433 differed by a factor of two. An early Tully-Fisher estimate, made by Tully himself,[1] gives 8.32 Mpc. Sabbi et al. (2018) obtained a similar value, $9.1 \pm 1.0$ Mpc, with the tip of the red giant branch (TRGB) method in HST images, although they themselves considered it uncertain. Tikhonov and Galazutdinova (2020) reanalyzed those data and concluded that Sabbi et al. had measured the onset of the asymptotic giant branch (AGB), one magnitude brighter than the true tip of the red giant branch. Taking this into account, they obtained a distance of $14.15 \pm 1.15$ Mpc. Finally, Scheuermann et al. (2022), using the luminosity function of 90 planetary nebulae observed with MUSE, obtained 18.94 (+0.39/−0.56) Mpc, and independently suggested the same confusion with the AGB. A reanalysis of the same data by Jacoby et al. (2024) gives $19.2 \pm 0.7$ Mpc.

A Type Ia supernova provides an independent estimate through the Tripp (1998) relation: $\mu = m_\mathrm{B} - M_\mathrm{B} + \alpha\, x_1 - \beta\, c$. With the SH0ES/Pantheon+ calibration values adopted by Seth et al. ($M_\mathrm{B} = -19.253$, $\alpha = 0.148$, $\beta = 3.09$; Riess et al. 2022; Brout et al. 2022), my data give $\mu = 30.94 \pm 0.16$, i.e. 15.4 Mpc, where the error includes an intrinsic dispersion of 0.12 mag. Fixing the color at the value of Seth et al. (2026) instead gives $\mu$ between 31.30 and 31.43 (18.2 to 19.3 Mpc), depending on which channels are used. Seth et al. obtain $\mu = 31.29$ (18.1 Mpc) with the same calibration, and $\mu = 31.02$ (15.9 Mpc) with the preliminary calibration of the ATLAS TITAN survey. As mentioned above, the two measurements with the same calibration differ by less than 4%.

The firmest conclusion is a negative one: at 9.1 Mpc, the peak of SN 2026ahvu would correspond to $M_\mathrm{B} \approx -17.9$, more than one magnitude fainter than a normal supernova, in contradiction with its perfectly normal stretch and color. That short distance is therefore ruled out. At 14.15 Mpc one would have $M_\mathrm{B} \approx -18.9$, and at 18.94 Mpc, $M_\mathrm{B} \approx -19.5$. The values derived from the supernova (15.4 to 19.3 Mpc depending on the analysis) fall between the revised TRGB and the planetary nebula luminosity function, somewhat closer to the latter with the SH0ES calibration. But calibration differences of 0.1 to 0.25 mag do not yet allow a decision between the two. As Seth et al. point out, a TRGB measurement with the James Webb Space Telescope would make SN 2026ahvu a good calibrator of the distance scale.

## Which star exploded?

**A companion that left no trace.** If the white dwarf had a normal companion, the ejecta of the explosion should hit it minutes to hours later. Kasen (2010) showed that this collision reheats the material and produces, during the first days, an excess of light over the curve powered by the radioactive decay of nickel. The excess is strongest in the ultraviolet and blue, grows with the separation between the stars (it is largest for a red giant), but is prominent only for about 10% of viewing angles, when the observer looks toward the collision region. In red bands it barely changes the shape of the rise.

In the present case, the early observations are excellent. Seth et al. place the first light on November 1 at 03:36 UT (MJD $61345.15 \pm 0.05$), just 1.03 days before discovery, and derive a rise time to maximum of $18.23 \pm 0.09$ days. The rise follows power laws with exponents 2.33 (GOTO $L$) and 1.76 (ATLAS $o$), without significant positive deviations. At discovery the supernova had an absolute magnitude $M_\mathrm{c} \approx -13.7$ (at 14.15 Mpc) or $-14.3$ (at 18.94 Mpc). In Kasen’s models, a red giant seen face-on would produce an excess close to $M_\mathrm{V} \approx -17$ at that phase. This scenario is therefore disfavored, although a main-sequence or helium companion, or an unfavorable orientation, cannot be excluded with optical photometry.

[1] Found in his Tully 3000 catalog of 1987, accessible online at the Extragalactic Distance Database: edd.ifa.hawaii.edu/dfirst.php?t=knwlt.

This point nonetheless holds a methodological lesson. In a preliminary analysis, adopting the initial non-detection published by GOTO ($L > 20.5$ on November 1 at 13 UT), the first ATLAS points seemed too bright for a normal rise and suggested precisely such an excess. GOTO later revised that epoch as a marginal detection ($L = 21.51 \pm 0.37$), which moves the first light earlier. With this correction the apparent excess disappears: the rise is simply shallower than the classical $t^2$ law. Evidently, conclusions about the progenitor depend critically on a few measurements in the first hours.

Other evidence points in the same direction. Bogdán and Ananna (2026) analyzed 95 ks of archival observations from the Chandra X-ray space telescope, obtained 1.9 and 11.7 years before the explosion, and found no photons at the position of the supernova. If there is no absorption beyond the Galactic foreground, this rules out a compact, hot white dwarf burning hydrogen steadily (a so-called supersoft X-ray source, as predicted by the classical single-degenerate channel), although cooler, expanded or absorbed photospheres remain possible. A MeerKAT observation five days after discovery detected no radio emission (< 0.22 mJy at 1.5 GHz; Cendes et al. 2026), which limits the amount of circumstellar material. Seth et al. detect no Na I D absorption in the host galaxy ($E(B-V)_{\text{host}} \leq 0.02$ mag), and the spectra show unburned carbon (C II) until six days before maximum.

**A "prompt" supernova.** The most surprising finding comes from archival HST and JWST images. Sarbadhicary et al. (2026) found two ultraviolet-bright star clusters only 0.19″ and 0.26″ from the supernova, with ages of 37 and 95 million years. The probability that a supernova from an old stellar population lies this close to a cataloged cluster by chance is only 0.4%. If SN 2026ahvu was born in one of them, it would be the first Type Ia supernova with a directly measured delay time (from star formation to explosion) shorter than 100 million years: a member of the “prompt” population, whose existence has so far been inferred only statistically. The most massive stars that still end as white dwarfs, of about 8 solar masses, live about 40 million years. The younger cluster would then imply an explosion almost immediately after the formation of the white dwarf, while the older and more massive one is a more natural birthplace.

**Two white dwarfs?** The absence of an early excess and of previous supersoft emission is consistent with the double-degenerate channel, although it does not prove it. In its usual version, two white dwarfs in a close orbit lose energy by emitting gravitational waves until they merge. But in less than 100 million years the system must form both white dwarfs and also complete that inspiral, which would require extremely tight initial orbits. An alternative would be a direct collision of two white dwarfs (not in a mutual orbit), which could occur in triple systems or in dense stellar environments. It is probably a rare mechanism, and although the association with young clusters makes it tempting, here the clusters have low masses ($10^3$ to $10^4$ solar masses) and the supernova lies about five effective radii from the nearest one. There are also alternative prompt channels: the double detonation of a white dwarf accreting helium from a helium-star companion, possible within about 100 million years (Bogdán and Ananna 2026), and hydrogen-stripped companions, with delays of about 40 million years (Sarbadhicary et al. 2026). The question remains open. The nebular-phase spectra that will be obtained in the coming months, in which a normal companion should reveal itself through hydrogen or helium stripped from its envelope, as well as post-explosion X-ray observations, will be decisive.

## Conclusions

With five epochs obtained with a 50 mm telescope, it was possible to recover the time of maximum of SN 2026ahvu to within hours, and a stretch and color consistent with those of the professional analysis, which is based on hundreds of measurements in six bands. The resulting distance lies between 15.4 and 19.3 Mpc depending on the color adopted, within the range of the professional results themselves and, like them, rules out the 9 Mpc value. The main instrumental limitation is the color term of the blue channel, which is easy to correct in the future. Beyond the exercise, SN 2026ahvu is an object of exceptional interest: a normal and very nearby Type Ia supernova, with no appreciable extinction, with a distance still in dispute and a progenitor that may have exploded less than 100 million years after it formed. Observations of its radioactive tail in the coming months, at magnitudes 15 and 16, remain within reach of small telescopes.

## Acknowledgments

I thank the AAVSO for the charts and comparison values, and the ATLAS, GOTO and LS4 teams for making their data public. The light-curve fitting was carried out with the assistance of Claude Opus 5.5 (Anthropic), which was given access to the sncosmo package. My work is partially funded by CONICET (PIP 112-2022-0100160 CO).